\documentclass{myiopjournal}

\newcommand{\Rm}{\mathbb{R}}

\newcommand{\Nm}{\mathbb{N}}

\newcommand{\be}{\[}
\newcommand{\ee}{\]}
\newcommand{\ba}{\[\begin{aligned}}
\newcommand{\ea}{\end{aligned}\]}

\newcommand{\ket}[1]{\left|#1\right\rangle}

\newcommand{\argmin}{\mathop{\mathrm{arg\,min}}}

\usepackage{amsmath}
\usepackage{amsthm,amssymb,mathrsfs}

\newtheorem{thm}{Theorem}[section]

\theoremstyle{remark}\newtheorem{rmk}[thm]{Remark}

\usepackage[round,authoryear]{natbib}
\setcitestyle{aysep={},citesep={,}}

\begin{document}

%\articletype{Article type} %	 e.g. Paper, Letter, Topical Review...

\title{Beam angle optimization for intensity-modulated radiation therapy using iterative quantum annealing with a surrogate model}

\author{Xinru Liu$^1$ and Manabu Machida$^{2,3,*}$\orcid{0000-0002-1830-0760}}

\affil{$^1$Graduate School of Systems Engineering, Kindai University, Higashi-Hiroshima 739-2116, Japan}

\affil{$^2$Department of Informatics, Faculty of Engineering, Kindai University, Higashi-Hiroshima 739-2116, Japan}

\affil{$^3$Fundamental Technology for Next Generation Research Institute, Kindai University, Higashi-Hiroshima 739-2116, Japan}

\affil{$^*$Author to whom any correspondence should be addressed.}

\email{machida@hiro.kindai.ac.jp}


\begin{abstract}
{\it Objective.} In intensity-modulated radiation therapy (IMRT), the 
selection of beam angles strongly affects the dose to organs at risk (OARs), 
and limiting the number of beams shortens the treatment time. Beam angle 
optimization (BAO) is, however, a combinatorial problem with many local 
minima, and evaluating each candidate set of angles requires solving a 
fluence map optimization problem. In this paper, we propose an iterative 
scheme that combines a surrogate model with quantum annealing to select a 
prescribed number of beam angles from a set of candidate angles.
{\it Approach.} For each evaluated set of 
angles, the fluence map optimization is solved exactly as a linear program 
that minimizes the weighted sum of the mean doses to the OARs while every 
voxel in the planning target volume receives at least the prescribed 
dose. A quadratic surrogate model of the optimal value is learned by ridge 
regression from the evaluated sets, and the resulting quadratic 
unconstrained binary optimization problem, in which the number of selected 
angles is imposed by a penalty term, is solved by quantum annealing.
{\it Main results.} We prove that the iteration terminates after finitely 
many steps and that it yields a globally optimal set of angles if the maximum 
number of iterations is sufficiently large, independently of the accuracy of 
the surrogate model and the quality of the samples obtained by quantum annealing. Numerical experiments using the D-Wave 
quantum annealer for the liver and prostate cases of the CORT dataset were 
performed to show the effectiveness of the proposed approach.
{\it Significance.} The proposed scheme provides a BAO method with guaranteed 
finite termination and global optimality, in which quantum annealing is used 
to generate promising candidates while each candidate is evaluated exactly.
\end{abstract}

\section{Introduction}
\label{intro}

Intensity-modulated radiation therapy (IMRT) is now a standard technique in radiation oncology, allowing the delivery of highly conformal dose distributions that spare organs at risk (OARs) while maintaining adequate coverage of the planning target volume (PTV) \citep{Bortfeld06,Cheung06,Rehman-etal18}. The clinical benefit of IMRT, however, comes at the cost of a difficult treatment planning problem, i.e., the inverse problem for finding beam intensities that best satisfy a set of competing dosimetric objectives. A mathematical problem which was closely related to inverse planning problem of IMRT was considered by Birkhoff in 1940 \citep{Birkhoff40}. After early trials including \cite{Proimos60} and \cite{Takahashi65}, today's inverse planning problem for IMRT was initiated by Brahme and his collaborators \citep{Brahme-Roos-Lax82,Lax-Brahme82}. The inverse planning becomes crucial when a tumor is adjacent to a radiosensitive organ such as the optic nerve \citep{Kreissl-etal12,Eckert-etal19,Shah-etal23}. See \cite{Ehrgott-etal10} and \cite{Censor-Unkelbach12} for inverse planning algorithms. In addition to IMRT, its variant volumetric modulated arc therapy (VMAT) has been developed \citep{Otto08,Teoh-etal11,Unkelbach-etal15}.

The selection of suitable beam directions has been of interest in IMRT \citep{Pugachev-etal00,Cho18}. Due to the complexity of designing a treatment plan, the IMRT planning problem is usually divided into three sequential subproblems: beam angle optimization (BAO), fluence map optimization, and multileaf collimator sequencing \citep{Cabrera-etal18}. Selecting a good set of beam angles leads to dose reduction to OARs \citep{Hoffmann-etal21}. In clinical practice, the risk of second malignancies after radiotherapy has been a concern \citep{Hall-Wuu03,Kry-etal05}. The more angles are used, the longer the treatment takes. Prolonged treatment times result in patient movement during treatment and the restrictive immobilization devices are particularly challenging for very sick patients. Hence BAO is of interest.

Since the fluence map optimization for a fixed set of angles is a linear program, beam angle optimization can be formulated as a mixed integer linear program (MILP) \citep{Lee-etal03}, and Benders decomposition, which alternates between selecting beam angles and solving the linear programs for the selected angles, was applied to BAO \citep{Lin-etal16}. Recently, beam angle optimization was formulated as a sparse mixed integer program and solved by combining second-order cone programming relaxation with deep inverse optimization \citep{Lei-etal25}. Pattern mining-based evolutionary multi-objective algorithm was developed \citep{Cao-etal25}. To reduce the computation time, iterative angle optimization approaches were used in \cite{Lim-etal08}. Furthermore, simulated annealing was used to solve a combination of the fluence map optimization and beam angle optimization problems \citep{Aleman-etal08}. A genetic algorithm was used with a surrogate model \citep{Dias-etal14}. The determination of the optimal beam configuration in IMRT is a continuous global non-convex optimization problem and the BAO problem has many varied local minima \citep{Craft07}.

Moreover, the concept of quantum mechanics was introduced \citep{Pakela-etal20}. Gradient-based methods can become trapped in local minima, while metaheuristics such as simulated annealing, Tabu search, and genetic algorithms generally require long computation times \citep{Nazareth-Spaans15}. Quantum annealing (QA) has emerged as a candidate approach for this class of combinatorial optimization problem. Rooted in the theoretical proposal of \cite{Kadowaki-Nishimori98}, QA solves a quadratic unconstrained binary optimization (QUBO) problem by seeking the ground state of a problem encoded as an Ising Hamiltonian and by evolving the quantum system through slowly varying transverse and longitudinal fields \citep{Santoro-etal02}. QA is physically realized on the D-Wave platform and has been applied to a wide range of NP-hard combinatorial problems \citep{McGeoch14}. Recently, the QA algorithm has been applied to a universal gate-based quantum computer \citep{Rautio-etal26}.

Using the D-Wave hardware, IMRT beamlet intensity optimization was solved with the formulation of a discretized clinical objective function as a QUBO problem \citep{Nazareth-Spaans15}. A quantum-inspired tunneling annealing algorithm for IMRT planning was proposed \citep{Pakela-etal20}. We refer the reader to a recent review of quantum computing applications in radiation oncology \citep{Rahimi-etal26}. More recently, Shinde et al.~\citep{Shinde-etal26} applied a hybrid quantum-classical mixed-integer programming formulation to beam angle optimization for proton therapy. 

\section{Methods}

\subsection{Binary variables}

Suppose that the number of voxels is $N$ and there are $M$ beamlets. Let $D\in\Rm^{N\times M}$ be the dose influence matrix. Here,$D_{ij}$ $[{\rm Gy}/{\rm MU}]$ is the dose that is delivered to the $i$th voxel per unit intensity of beamlet $j$. Let $x\in\Rm^M$ be the vector of beamlet fluences with $x_j$ ($\ge0$) the fluence value of the $j$th beamlet.

Suppose that there is a PTV and there are $K$ OARs. We suppose that there are $L$ angles. Let $q\in\Nm^L$ be a vector with $q_l\in\{0,1\}$ ($l=1,\dots,L$), i.e., $q=(q_l)$. Define
\be
Q:=\left\{q\in\{0,1\}^L;\;\sum_{l=1}^Lq_l\neq0\right\}.
\ee
We note that the number of elements in $Q$ is $|Q|=2^L-1$. We will consider $q\in Q$. Let $\bar{L}\in\{1,\dots,L\}$ be the desired number of angles.

We write $x^{(l)}\in\Rm^{M_l}$ ($1\le l\le L$, $\sum_{l=1}^LM_l=M$), where $x=x^{(1)}\oplus\cdots\oplus x^{(L)}$. For an angle $l$ ($1\le l\le L$), dose influence matrices for PTV and OAR are denoted by $D^{{\rm(PTV)}(l)}\in\Rm^{N_{\rm PTV}\times M_l}$, $D^{{\rm(OAR)}(k,l)}\in\Rm^{N_{{\rm OAR},k}\times M_l}$ ($k=1,\dots,K$). These matrices are submatrices of $D$:
\be
D=\left(D^{(1)}\quad\cdots\quad D^{(L)}\right),\quad D^{(l)}\in\Rm^{N\times M_l},
\ee
where $D^{(l)}$ consists of the columns for the beamlets of angle $l$. Let $\mathcal{V}_{\rm PTV}\subset\{1,\dots,N\}$ and $\mathcal{V}_{{\rm OAR},k}\subset\{1,\dots,N\}$ be the sets of indices of the voxels in the PTV and in the $k$th OAR, respectively. Here, $|\mathcal{V}_{\rm PTV}|=N_{\rm PTV}$ and $|\mathcal{V}_{{\rm OAR},k}|=N_{{\rm OAR},k}$. Matrices $D^{{\rm(PTV)}(l)}$ and $D^{{\rm(OAR)}(k,l)}$ are submatrices of $D^{(l)}$ consisting of the rows in $\mathcal{V}_{\rm PTV}$ and $\mathcal{V}_{{\rm OAR},k}$, respectively.

Since the dose grid contains voxels that belong to neither the PTV nor the OARs and the structures may overlap, $N_{\rm PTV}+\sum_{k=1}^KN_{{\rm OAR},k}\neq N$ in general.

\subsection{Fluence map optimization for a fixed set of beam angles}

Let us split the optimization into two steps: Step 1 for learning a surrogate model of $f_*$ for OAR and Step 2 for obtaining the optimal set of angles with QA. QA is applied to the learned quadratic surrogate, and each candidate is then evaluated exactly with the linear program.

According to \cite{Craft-etal14}, we minimize the dose to the OARs while keeping the dose to the PTV above a prescribed threshold.

For a given set of angles $q$, we find the beamlet fluences. We introduce
\begin{equation}
f(x)=f(x;q)=c^Tx=\sum_{l=1}^Lc^{(l)T}x^{(l)},
\label{minf}
\end{equation}
where $T$ means transpose, $\Rm^M\ni c=c^{(1)}\oplus\cdots\oplus c^{(L)}$, and elements of $c^{(l)}=c^{(l)}(q)\in\Rm^{M_l}$ are given by
\be
c_j^{(l)}(q)
=q_l\sum_{k=1}^K\frac{\lambda_k}{N_{{\rm OAR},k}}\sum_{i=1}^{N_{{\rm OAR},k}}D_{ij}^{{\rm(OAR)}(k,l)}.
\ee
Here, nonnegative constants $\lambda_k$ are weights for OARs. Thus, $f(x)$ is the weighted sum of the mean doses to the OARs.

When we find an optimized $x_*=x_*(q)$ that minimizes $f(x)$, we impose $0\le x_j\le q_lx_{\rm max}$ ($x_j\in x^{(l)}$; $x_{\rm max}$ is a given positive constant) and
\begin{equation}
\left\{\sum_{l=1}^Lq_lD^{{\rm(PTV)}(l)}x^{(l)}\right\}_i\ge \eta_i,\quad
1\le i\le N_{\rm PTV},
\label{condPTV}
\end{equation}
for which every PTV voxel receives a dose at least $\eta_i>0$.

Let $\Lambda(q)=\{l\in\{1,\dots,L\};\;q_l=1\}$ be the set of usable angles. Let $\nu=|\Lambda(q)|=\sum_{l=1}^Lq_l$ be the number of elements in $\Lambda(q)$. Using the usable angles $l_1,\dots,l_{\nu}\in\Lambda(q)$ ($l_1<\cdots<l_{\nu}$), we define
\be
A_q=\left(-D^{{\rm(PTV)}(l_1)}\quad\cdots\quad -D^{{\rm(PTV)}(l_{\nu})}\right).
\ee
We write
\be
b_i=-\eta_i,\quad 1\le i\le N_{\rm PTV},\quad
\Rm^{M_{l_1}+\cdots+M_{l_{\nu}}}\ni x_q=x^{(l_1)}\oplus\cdots\oplus x^{(l_{\nu})}.
\ee
Then the condition (\ref{condPTV}) can be written as
\begin{equation}
\{A_qx_q\}_i\le b_i,\quad 1\le i\le N_{\rm PTV}
\label{eaAxb}
\end{equation}
for unknown $x_q$.

For $q\in Q$, we define
\be
X(q)=\left\{x\in\Rm^M;\;0\le x_j\le q_lx_{\rm max}\;(x_j\in x^{(l)}),\;
\{A_qx_q\}_i\le b_i,\;1\le i\le N_{\rm PTV}\right\}.
\ee
We will find
\begin{equation}
x_*(q)=\argmin_{x\in X(q)}f(x;q).
\label{LP}
\end{equation}
To this end, we use the dual revised simplex method \citep{Huangfu-Hall18}. Since (\ref{LP}) is a linear program, the optimal value $f_*(q)$ is the global minimum for each set of angles $q$. We introduce $x_*^{(l)}(q)$ similar to $x^{(l)}$:
\be
x_*(q)=x_*^{(1)}(q)\oplus\cdots\oplus x_*^{(L)}(q).
\ee

\subsection{Iterative quantum annealing with a surrogate model}

\subsubsection{Step 0 (Preliminaries)}

We consider
\be
Q_{\bar{L}}=\left\{q\in Q;\;\sum_{l=1}^Lq_l=\bar{L}\right\},\quad
|Q_{\bar{L}}|=\begin{pmatrix}L\\ \bar{L}\end{pmatrix}.
\ee
We write
\be
f_*(q)=f\left(x_*(q);q\right).
\ee

We make a set $\mathcal{D}$ of evaluated sets of angles and choose sets of angles in $Q_{\bar{L}}$ that are not in $\mathcal{D}$ one by one and solve (\ref{LP}). We denote them by $q^{[1]},q^{[2]},\dots$. If $X(q^{[m]})\neq\varnothing$, we add $(q^{[m]},f_*(q^{[m]}))$ to $\mathcal{D}$. Otherwise if $X(q)=\varnothing$ for a selected $q^{[m]}$, we add $(q^{[m]},f_{\rm max})$ to $\mathcal{D}$. Here, $f_{\rm max}$ is arbitrary at this moment but will be updated in Step 1. We continue until $\mathcal{D}$ contains $n_q$ sets with $X(q)\neq\varnothing$. Thus,
\be
\mathcal{D}=\left\{(q^{[m]},y_m);\;m=1,\dots,n_t\right\},\quad
n_t=|\mathcal{D}|,
\ee
where $y_m=f_*(q^{[m]})$ if $X(q^{[m]})\neq\varnothing$ and $y_m=f_{\rm max}$ otherwise. We write $y=(y_m)\in\Rm^{n_t}$.

Let $n$ be the number of iterations. Set $n=0$ and let $q^{(0)}$ be the best set in $\mathcal{D}$, i.e., the set with the lowest value of $f_*$ among the sets in $\mathcal{D}$ with $X(q)\neq\varnothing$.

If all elements of $Q_{\bar{L}}$ are in $\mathcal{D}$, we stop the iteration.

\subsubsection{Step 1 (Learning)}

For each $(q,f_{\rm max})\in\mathcal{D}$, the value $f_{\rm max}$ is updated such that $f_{\rm max}$ is not too large but becomes larger than all values of $f_*$ in $\mathcal{D}$. We set
\be
f_{\rm max}=\max_{q\in \mathcal{D}_+}{f_*(q)}
+\max\left(\max_{q\in \mathcal{D}_+}{f_*(q)}-\min_{q\in \mathcal{D}_+}{f_*(q)},\;
\epsilon\left(\max_{q\in\mathcal{D}_+}{f_*(q)}+1\right)\right),
\ee
where $\epsilon>0$ is a tiny constant and $\mathcal{D}_+$ is the set of $q$ in $\mathcal{D}$ with $X(q)\neq\varnothing$.

We approximate $f(x_*(q);q)$ with the following surrogate model:
\be
F(q)=\theta_0+E(q),
\ee
where
\be
E(q)=\sum_{l=1}^La_lq_l+\sum_{l=1}^{L-1}\sum_{l'=l+1}^Lb_{ll'}q_lq_{l'}.
\ee
The number of coefficients $\theta_0,a_l,b_{ll'}$ is
\be
1+L+\frac{L(L-1)}{2}
\ee

We define a vector
\be
\theta=\left(\theta_0,a_1,\dots,a_L,b_{12},b_{13},\dots,b_{1L},b_{23},\dots,b_{L-1,L}\right)^T.
\ee
For a given $q$, we introduce
\be
\phi_1(q)=\left(q_1,\dots,q_L\right),\quad
\phi_2(q)=\left(q_1q_2,\dots,q_1q_L,q_2q_3,\dots,q_{L-1}q_{L}\right).
\ee
Then define
\be
\phi(q)=\left(1,\phi_1(q),\phi_2(q)\right)^T.
\ee

For used angles $q^{[1]},\dots,q^{[n_t]}$ that are in $\mathcal{D}$ ($n_t=|\mathcal{D}|$ is the current number of elements), we solve
\be
\min_{\theta}\sum_{m=1}^{n_t}\left(y_m-F(q^{[m]})\right)^2+
\alpha\|\theta\|_{\ell^2}^2,
\ee
where we introduced the regularization parameter $\alpha>0$ to have a unique solution $\theta_*$. Noting that $F(q^{[m]})=\phi(q^{[m]})^T\theta$, the solution is obtained as
\be
\theta_*=\left(\Phi^T\Phi+\alpha I\right)^{-1}\Phi^Ty,
\ee
where $I$ is the identity and
\be
\Phi=\begin{pmatrix}
\phi(q^{[1]})^T\\ \vdots \\ \phi(q^{[n_t]})^T
\end{pmatrix}\in\Rm^{n_t\times(1+L(L+1)/2)}.
\ee

\subsubsection{Step 2 (Quantum annealing)}

Using $\theta_*$, we write Hamiltonian $\mathcal{H}_0$ as
\be
\mathcal{H}_0(q)=\sum_{l=1}^{L-1}\sum_{l'=l+1}^Lb_{*,ll'}q_lq_{l'}+\sum_{l=1}^La_{*,l}q_l.
\ee
We give $\mathcal{H}(q)$ as
\begin{equation}
\mathcal{H}(q)
=\mathcal{H}_0(q)+\gamma\left(\sum_{l=1}^Lq_l-\bar{L}\right)^2-\gamma\bar{L}^2
=\sum_{i=1}^{L-1}\sum_{j=i+1}^LJ_{ij}q_iq_j+\sum_{i=1}^Lh_iq_i,
\label{hami}
\end{equation}
where
\be
J_{ij}=b_{*,ij}+2\gamma,\quad h_i=a_{*,i}+\gamma-2\gamma\bar{L}.
\ee
The positive constant $\gamma$ is given by
\be
\gamma=\gamma_0\max_i\left(|a_{*,i}|+\sum_{j\neq i}|b_{*,ij}|\right),
\ee
where $\gamma_0>0$ is a constant and $b_{*,ji}=b_{*,ij}$ for $i<j$. Aiming at minimizing $f(x_*(q);q)$ under the condition $q\in Q_{\bar{L}}$, we consider the problem of finding the ground state of $\mathcal{H}(q)$.

QA is performed multiple times because the output of quantum annealing is stochastic. Among these outputs, choose at most $n_c$ unused solutions in $Q_{\bar{L}}$ with lowest Hamiltonian values. Then we solve (\ref{LP}) for these angles and add these sets $(q,f_*(q))$ to $\mathcal{D}$. If the PTV cannot be covered by the angles in $q$ and $X(q)=\varnothing$, we add $(q,f_{\rm max})$ to $\mathcal{D}$. If no unused solution is found, we choose the next $q\in Q_{\bar{L}}$ in a given order that is not in $\mathcal{D}$ (alternatively we can choose $q\in Q_{\bar{L}}$, $q\notin\mathcal{D}$ randomly).

Set $n\leftarrow n+1$ and record the best set, i.e., $(q,f_*(q))$ of the lowest $f_*(q)$ in $\mathcal{D}$, as $q^{(n)}$.

\subsubsection{Step 3 (Iteration)}

Return to Step 1. The iteration stops if the best set $(q,f_*(q))$ does not improve during $n_p$ iterations, i.e.,
\be
f_*(q^{(n)})=f_*(q^{(n-n_p)}),\quad n\ge n_p.
\ee
Moreover the iteration stops if all elements of $Q_{\bar{L}}$ are in $\mathcal{D}$, or the number of iterations reaches a given maximum number $n_{\rm max}$.

\subsection{Convergence}

Define
\be
Q_{\bar{L}}^+=\left\{q\in Q_{\bar{L}};\;X(q)\neq\varnothing\right\}.
\ee
We introduce
\be
f_{\rm opt}=\min_{q\in Q_{\bar{L}}^+}f_*(q),\quad
Q_{\rm opt}=\left\{q\in Q_{\bar{L}}^+;\;f_*(q)=f_{\rm opt}\right\}.
\ee

\begin{thm}
\label{thm1}
We assume that $|Q_{\bar{L}}^+|\ge n_q\ge1$, so that Step 0 can be completed. If $n_{\rm max}\ge |Q_{\bar{L}}|-n_q$ and $n_p\ge |Q_{\bar{L}}|-n_q$, then the algorithm stops after the $n$th iteration, where $n\le\min\{n_{\rm max},|Q_{\bar{L}}|-n_q\}$. Moreover, $q^{(n)}\in Q_{\rm opt}$.
\end{thm}

\begin{proof}
We consider the set of angle sets that have been evaluated by (\ref{LP}) at the end of the $n$th iteration. For $n\ge0$, let $V_n$ be the set of $q\in Q_{\bar{L}}$ such that $(q,y)\in\mathcal{D}$ for some $y$ after the $n$th iteration (after the $0$th iteration means the end of Step 0). Since $|Q_{\bar{L}}^+|\ge n_q\ge 1$, $\mathcal{D}$ contains $n_q$ sets with $X(q)\neq\varnothing$ at the end of Step 0. Hence, $|V_0|\ge n_q$.

In the case of $V_0=Q_{\bar{L}}$, the algorithm stops at the end of Step 0 because all elements of $Q_{\bar{L}}$ are in $\mathcal{D}$. The best set recorded last is $q^{(0)}$. Thus, the claim holds with $n=0$ if $q^{(0)}\in Q_{\rm opt}$, which will be shown below.

Assume $V_0\neq Q_{\bar{L}}$. If the algorithm reaches Step 2 of the $n$th iteration for $n\ge1$, then $V_{n-1}\neq Q_{\bar{L}}$. Since at least one $q$ is added to $\mathcal{D}$ at the end of Step 2, we have
\begin{equation}
|V_0|+n\le|V_n|\le|Q_{\bar{L}}|.
\label{thm_eq1}
\end{equation}
We note that each element of $Q_{\bar{L}}$ is evaluated by (\ref{LP}) at most once. By (\ref{thm_eq1}), at most $|Q_{\bar{L}}|-|V_0|$ iterations can be performed, and by Step 3 at most $n_{\rm max}$ iterations are performed. Hence, the algorithm stops in Step 3 of the $n$th iteration for some $n\ge1$ with
\be
n\le\min\{n_{\rm max},|Q_{\bar{L}}|-|V_0|\}\le
\min\{n_{\rm max},|Q_{\bar{L}}|-n_q\}.
\ee

On the other hand, when the calculation stops at the $n$th iteration, one of the following three is satisfied: $V_n=Q_{\bar{L}}$,
$n\ge n_p\ge |Q_{\bar{L}}|-n_q\ge |Q_{\bar{L}}|-|V_0|$, or
$n=n_{\rm max}\ge|Q_{\bar{L}}|-n_q\ge |Q_{\bar{L}}|-|V_0|$. 
For the latter two cases, we have $|V_n|\ge |V_0|+n\ge |Q_{\bar{L}}|$. Hence, $V_n=Q_{\bar{L}}$ in any case. Thus, all elements of $Q_{\bar{L}}$ are in $\mathcal{D}$ after the $n$th iteration (after Step 0 if $n=0$).

Finally, we show that the best set is optimal. The algorithm stops with $q^{(n)}$ as the best set recorded last, where $n\le\min\{n_{\rm max},|Q_{\bar{L}}|-n_q\}$ and $V_n=Q_{\bar{L}}$. Hence, every $q\in Q_{\bar{L}}$ with $X(q)\neq\varnothing$ has been evaluated, and its pair $(q,f_*(q))$ is in $\mathcal{D}$. Thus, there is at least one such $q$. If $n=0$, then by Step 0, $q^{(0)}$ is the set with the lowest value of $f_*$ in $\mathcal{D}$. For $n\ge1$, the pair with the lowest value in $\mathcal{D}$ is recorded as $q^{(n)}$ in Step 2, i.e., $q^{(n)}$ has the lowest value of $f_*$ among the sets $q$ in $\mathcal{D}$ with $X(q)\neq\varnothing$. When the iteration is terminated, all $q\in Q_{\bar{L}}$ with $X(q)\neq\varnothing$ are in $\mathcal{D}$. Hence, $q^{(n)}$ is a set with the lowest value of $f_*$ among all $q\in Q_{\bar{L}}$ with $X(q)\neq\varnothing$. Therefore, $f_*(q^{(n)})=f_{\rm opt}$ and $q^{(n)}\in Q_{\rm opt}$.
\end{proof}

\begin{rmk}
The above theorem guarantees that the algorithm terminates after finitely many iterations even if $n_{\rm max}=\infty$ and if the algorithm is run long enough, it returns a globally optimal set of angles. The theorem does not depend on the quality of the surrogate model or of the quantum annealer. The theorem holds if Step 2 is solved by local search or exhaustive search instead of quantum annealing because every iteration adds at least one new element of $Q_{\bar{L}}$ to $\mathcal{D}$. The optimization problem (\ref{LP}) is solved at most $|Q_{\bar{L}}|$ times in the worst case. The advantage of the surrogate model is that the optimal set may be evaluated much earlier because the surrogate model ranks the candidates. In practice, $|Q_{\bar{L}}|$ is very large, and we can choose $n_p$ and $n_{\rm max}$ much smaller than $|Q_{\bar{L}}|-n_q$.
\end{rmk}

\section{Results}

In this section, we test our proposed algorithm using the D-Wave annealer. We set $\eta_i=1$, $\epsilon=10^{-12}$, $x_{\rm max}=100$, $n_{\rm max}=1000$, $n_q=20$, $n_c=5$, $\alpha=0.01$, $\gamma_0=1.2$. In each iteration, we performed $1000$ annealing runs on the D-Wave quantum annealer. For comparison, the optimization problem was alternatively solved with a mixed integer programming approach \citep{Lee-etal03,Lin-etal16}.

\begin{figure}
\centering
\includegraphics[width=0.45\textwidth]{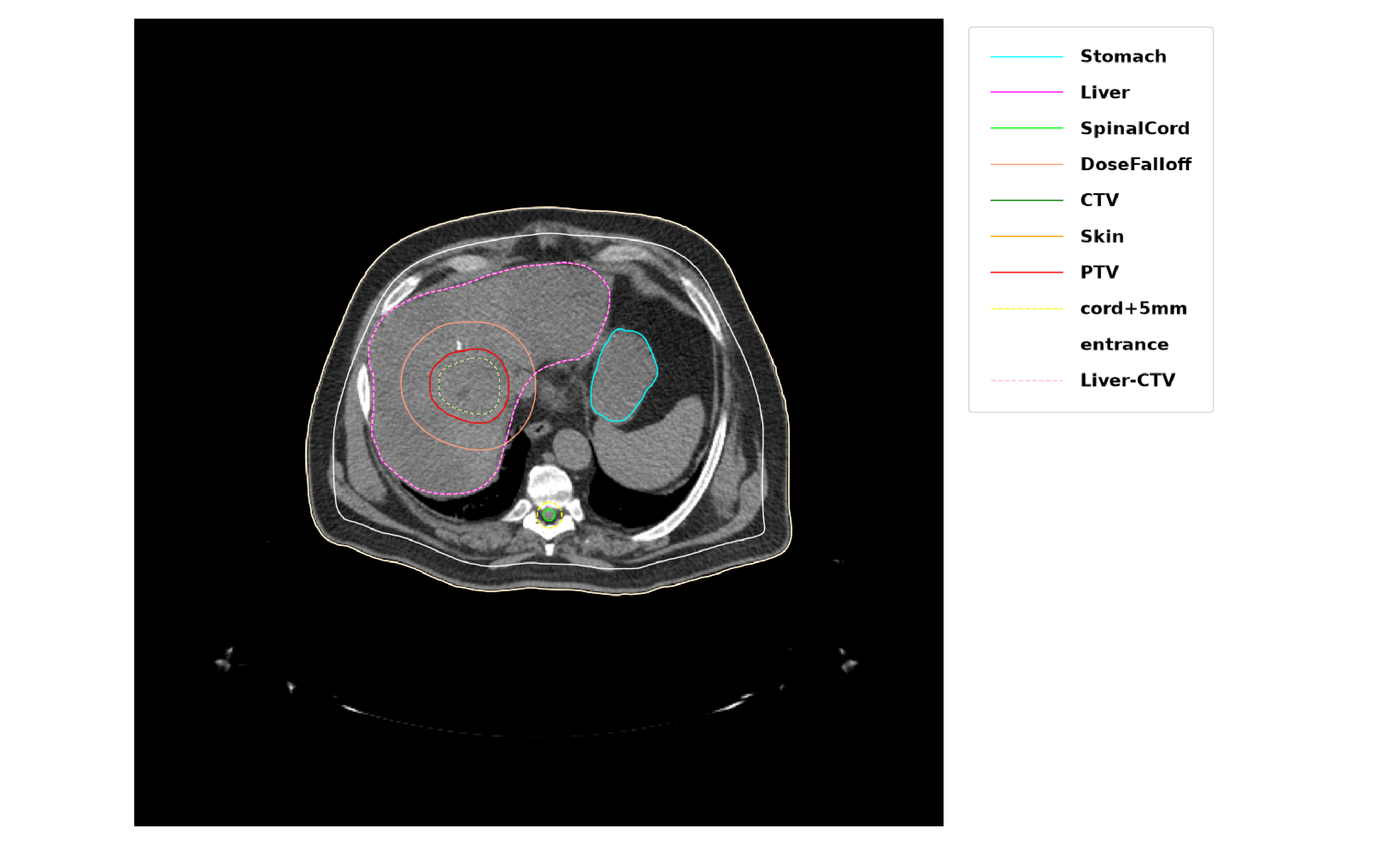}
\hspace{5mm}
\includegraphics[width=0.35\textwidth]{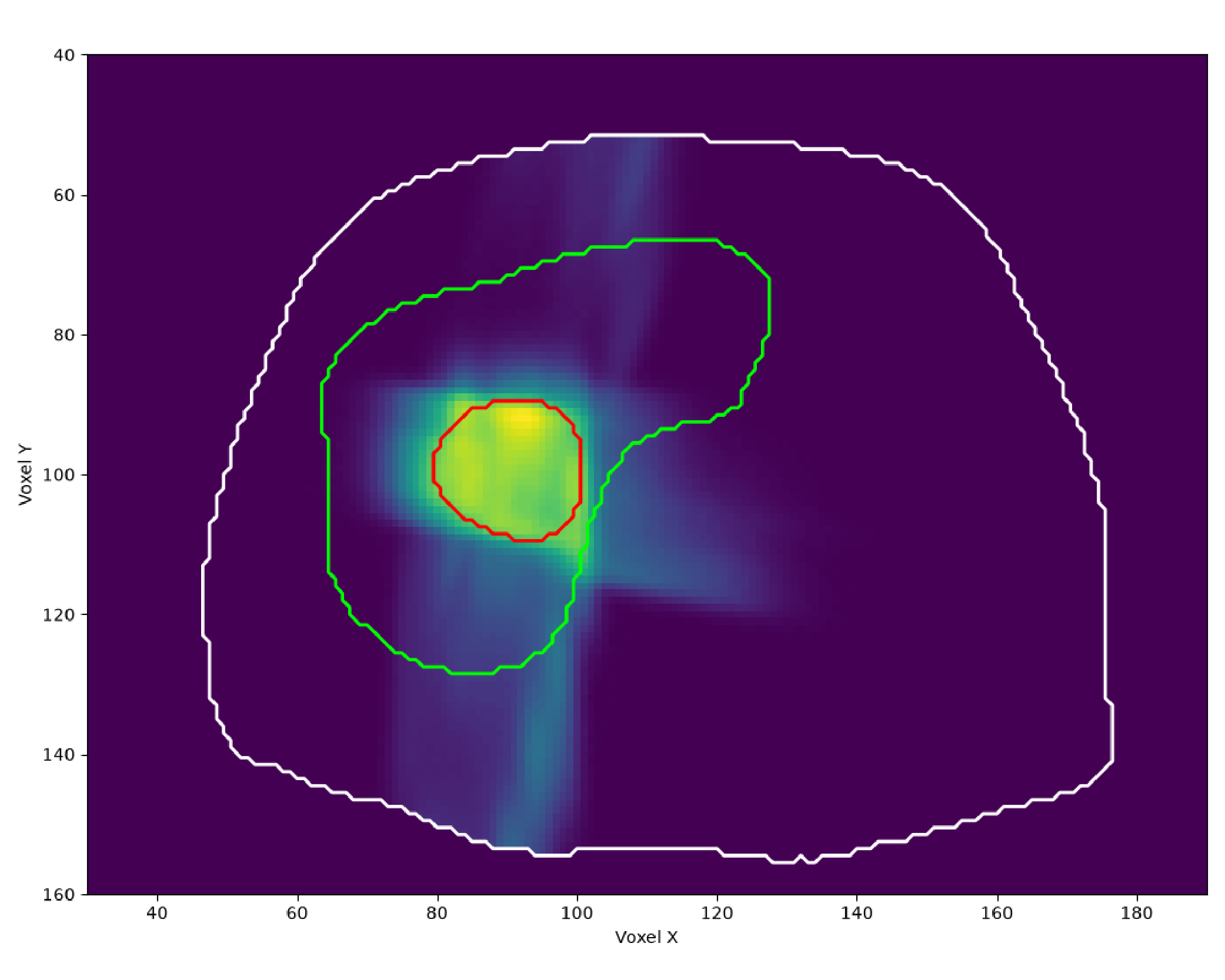}
\caption{
(Left) The liver CT image. (Right) The fluence map $Dx_*(q^{(n)})$ which was obtained by the proposed algorithm with the D-Wave quantum annealer. We set $L=7$, $\bar{L}=3$.
}
\label{liver_L7}
\end{figure}

\begin{figure}
\centering
\includegraphics[width=0.3\textwidth]{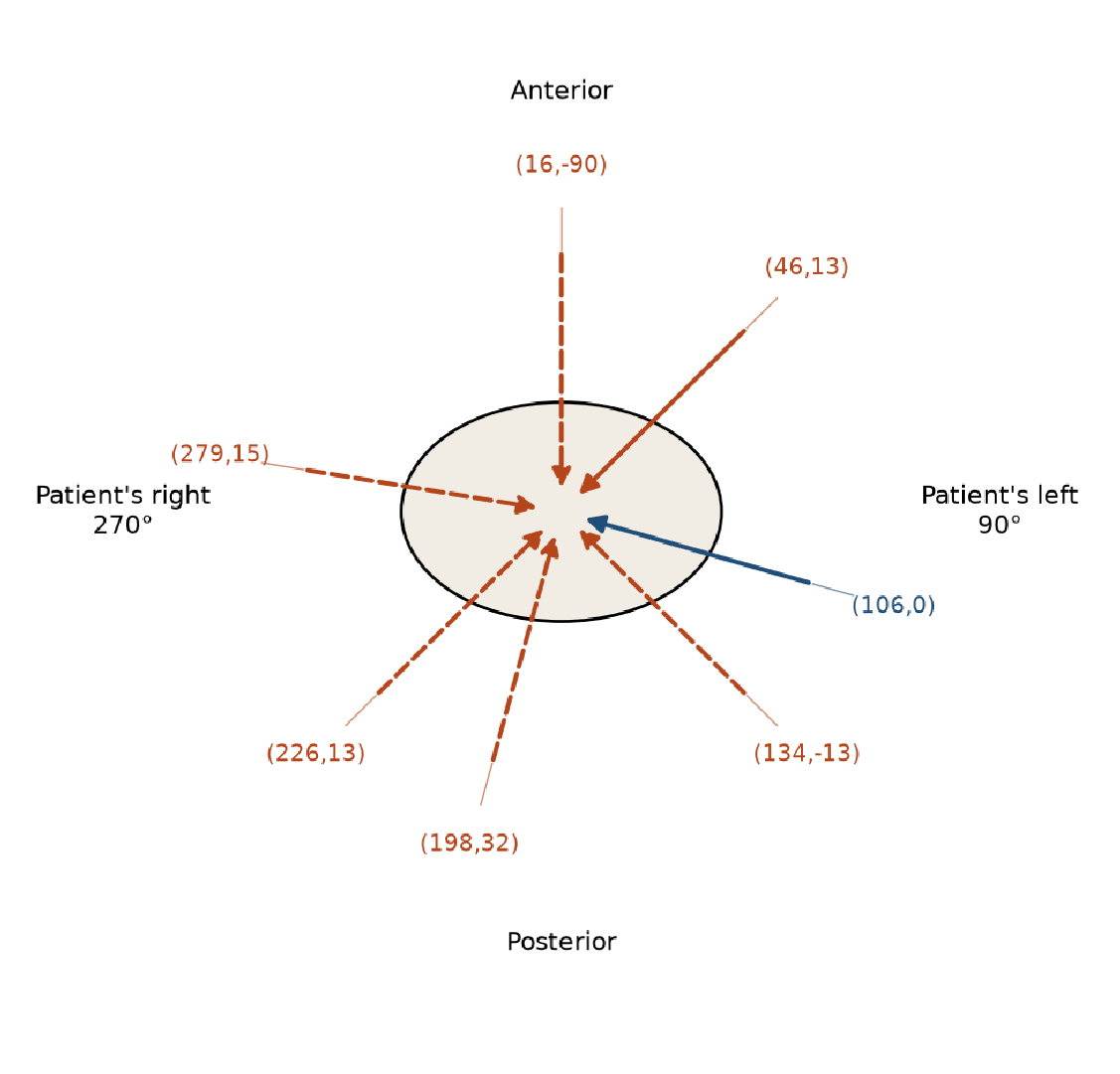}
\includegraphics[width=0.3\textwidth]{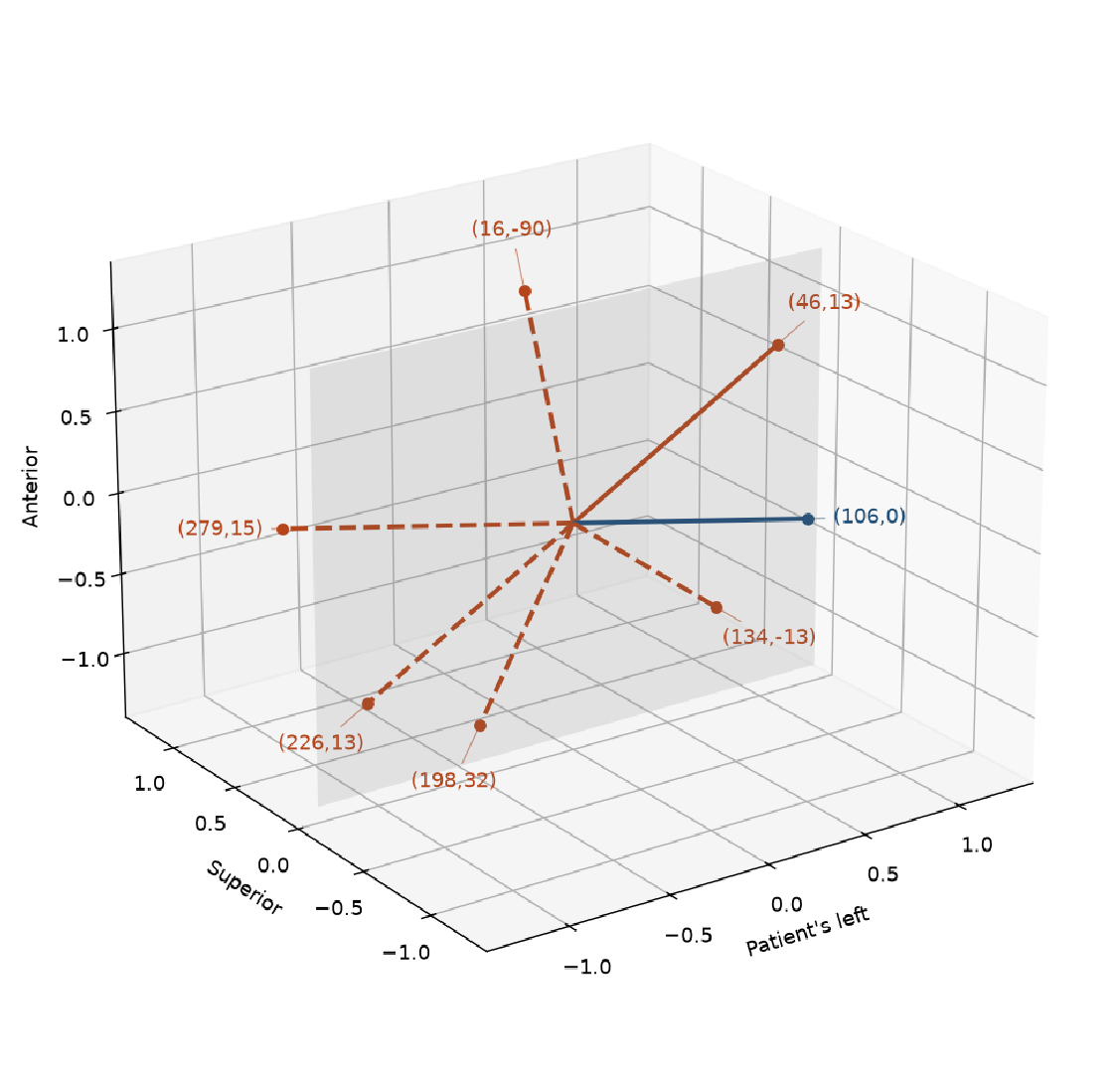}
\includegraphics[width=0.3\textwidth]{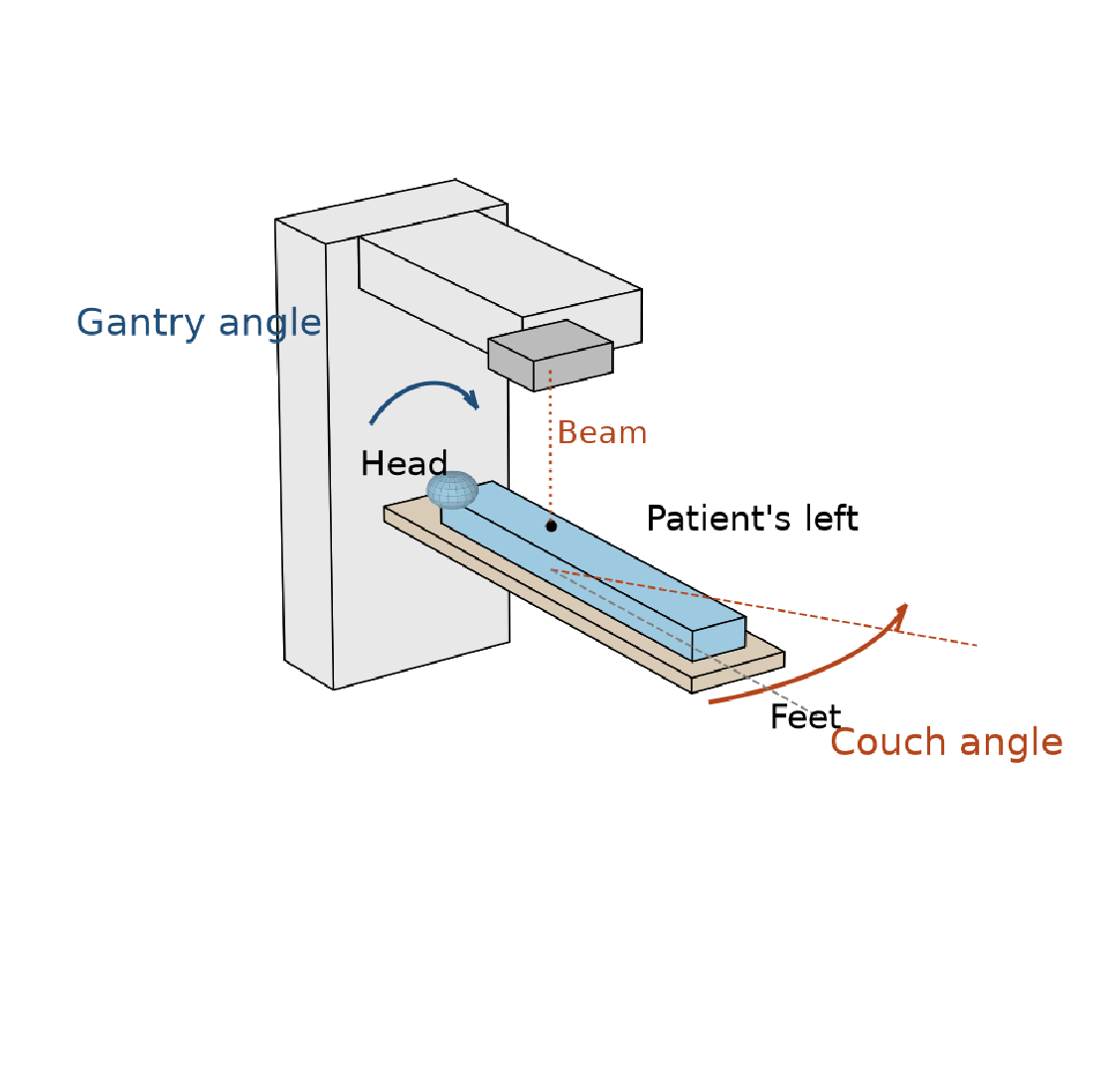}
\caption{
The candidate angles for Fig.~\ref{liver_L7}. (Left) The angles on the slice plane. (Middle) The angles in the three-dimensional space. (Right) Discription of the gantry and couch angles.
}
\label{liver_angles}
\end{figure}

We consider a target in the liver as shown in the CT image in the left panel of Fig.~\ref{liver_L7}. We first set $L=7$, $\bar{L}=3$. The gantry and couch angles are given as $(16,-90)$, $(46,13)$, $(106,0)$, $(134,-13)$, $(198,32)$, $(226,13)$, and $(279,15)$. These angles are shown in Fig.~\ref{liver_angles}. 
We set $K=3$ ($k=1$ for liver, $k=2$ for heart, and $k=3$ for entrance) and 
$\lambda_1=1$, $\lambda_2=1$, and $\lambda_3=0.6$. Furthermore, we set $n_p=5$.

In the right panel of Fig.~\ref{liver_L7}, the obtained fluence map $Dx_*(q^{(n)})$ by IMRT for the liver is shown. By the optimization, gantry and couch angles $(16,-90)$, $(198,32)$, $(279,15)$ were selected. We illustrate the gantry and couch angles in Fig.~\ref{liver_angles}.

\begin{figure}
\centering
\includegraphics[width=0.35\textwidth]{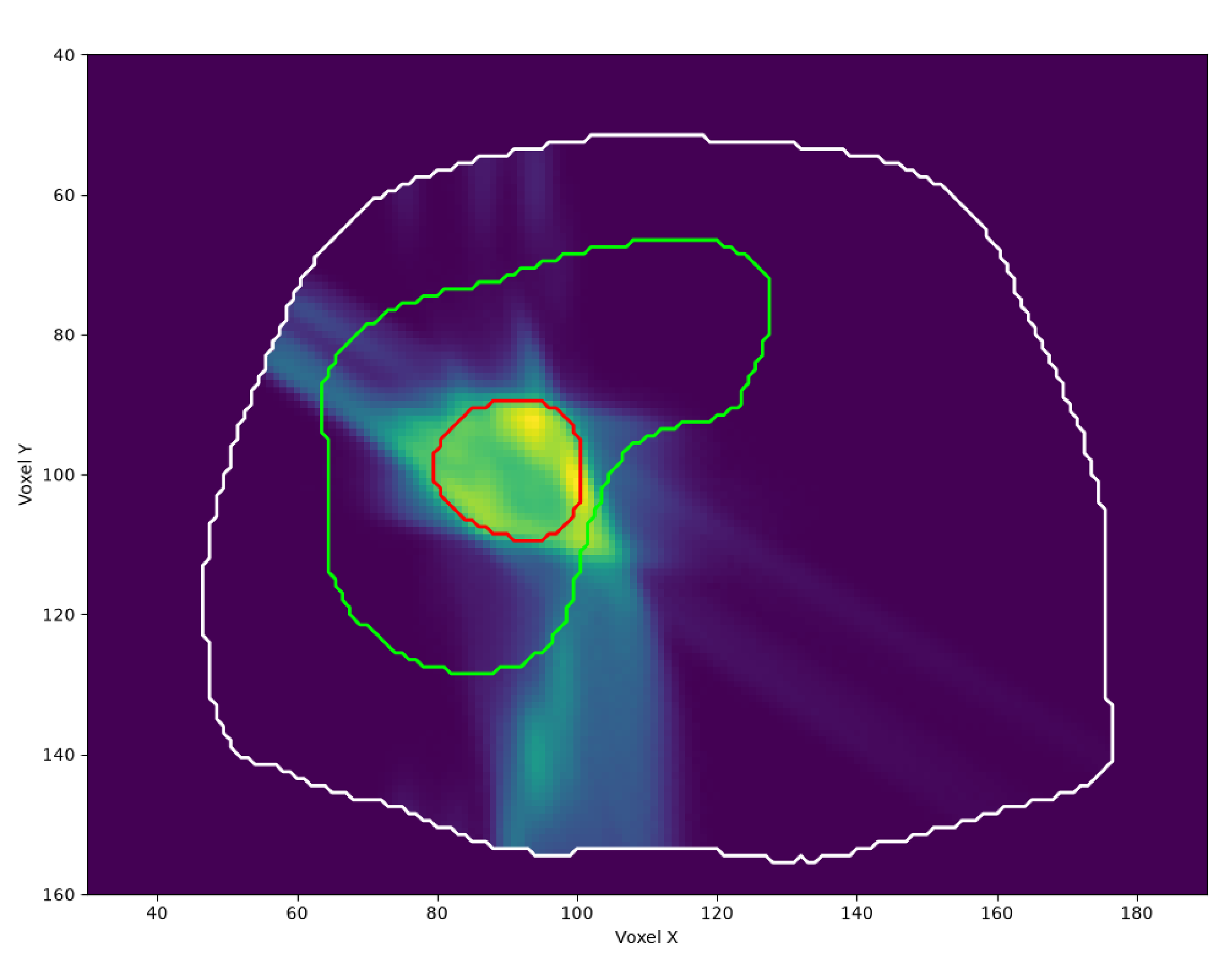}
\hspace{5mm}
\includegraphics[width=0.35\textwidth]{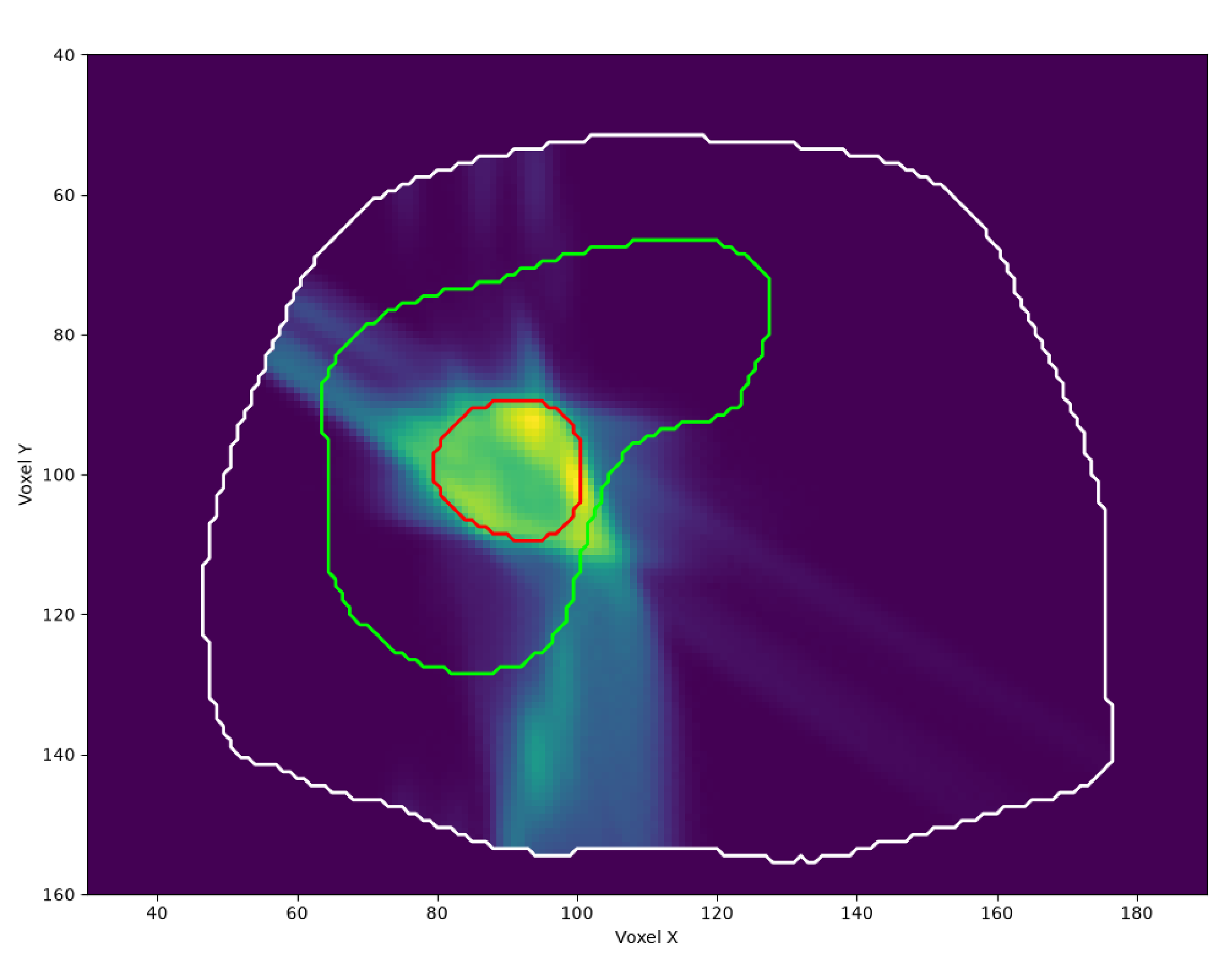}
\caption{
The fluence map $Dx_*(q^{(n)})$ for $L=12$, $\bar{L}=6$. (Left) The proposed algorithm with the D-Wave quantum annealer. (Right) For comparison, the fluence map was obtained by MILP.
}
\label{liver_L12}
\end{figure}

In Fig.~\ref{liver_L12}, we considered the total of $12$ angles ($L=12$), for which the gantry and couch angles were 
$(16,-90)$, $(46,13)$, $(74,0)$, $(106,0)$, $(134,-13)$, $(164,-90)$, 
$(198,32)$, $(226,13)$, $(254,0)$, $(279,15)$, $(302,0)$, and $(342,32)$. 
By setting $\bar{L}=6$, we started the iteration with the first six sets of angles in the above list. In the left panel of Fig.~\ref{liver_L12}, the result for the proposed algorithm with the D-Wave quantum annealer is shown. In the right panel of Fig.~\ref{liver_L12}, to ensure that the obtained fluence map is optimal, we obtained $f_*(q)$ by MILP. In both cases, the following six sets of angles were selected: 
$(16,-90)$, $(134,-13)$, $(164,-90)$, $(279,15)$, $(302,0)$, and $(342,32)$.

\begin{figure}
\centering
\includegraphics[width=0.45\textwidth]{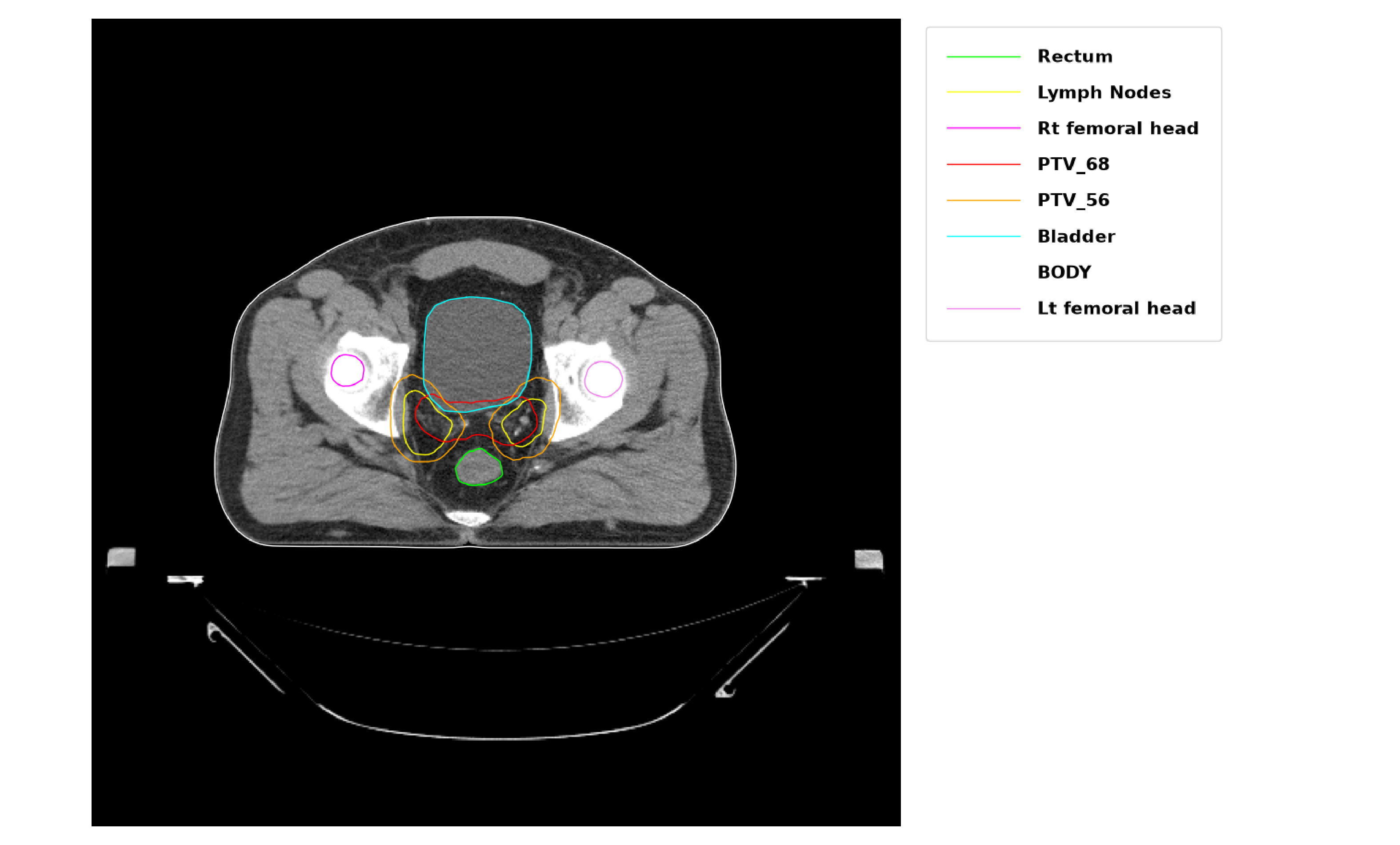}
\hspace{5mm}
\includegraphics[width=0.35\textwidth]{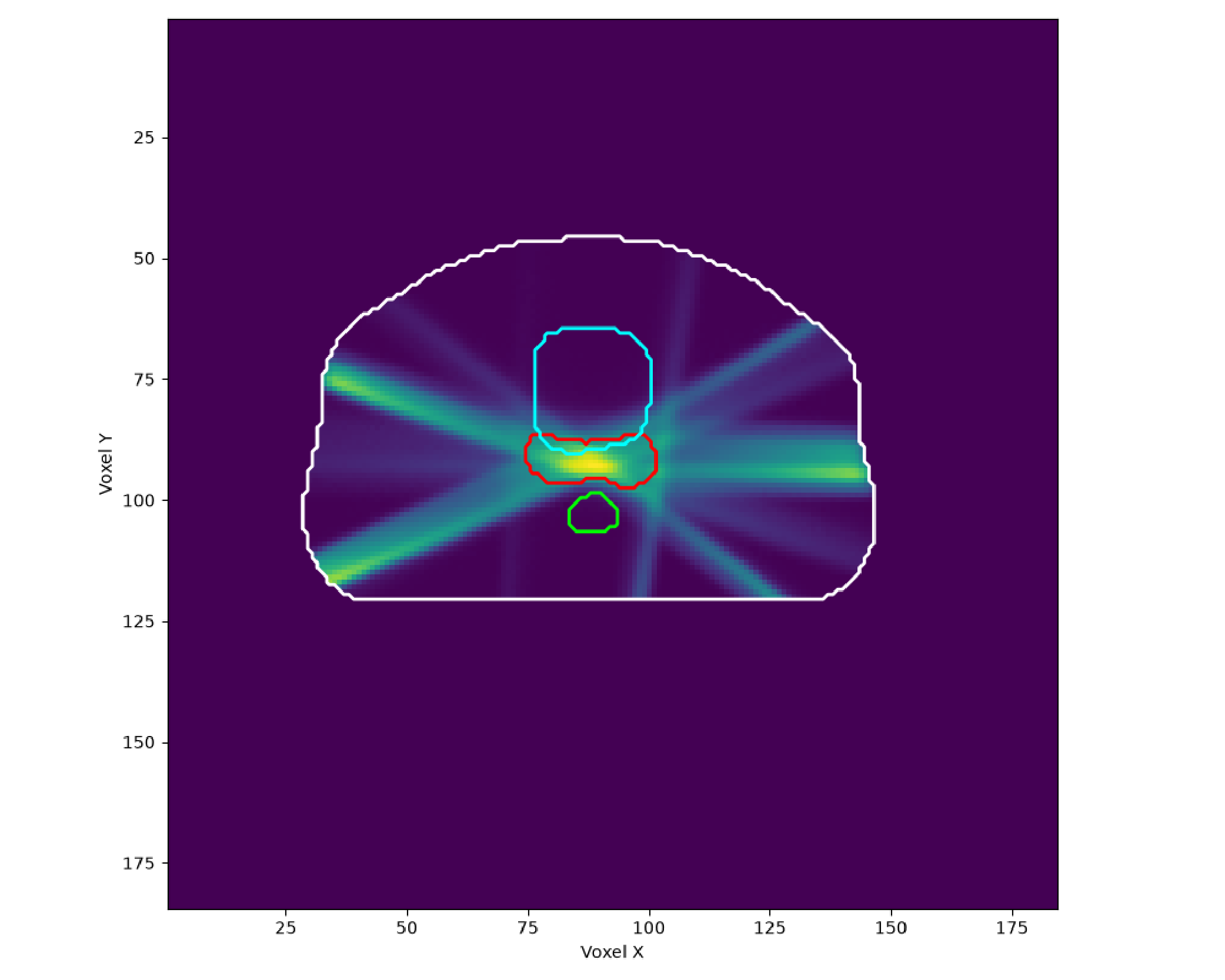}
\caption{
(Left) The prostate CT image. (Rifht) The fluence map $Dx_*(q^{(n)})$ which was obtained by the proposed algorithm with the D-Wave quantum annealer. We set $L=12$, $\bar{L}=6$.
}
\label{prostate_L12}
\end{figure}

Similarly in Fig.~\ref{prostate_L12}, we peformed IMRT for the prostate for $L=12$, $\bar{L}=6$. The weights for OARs were $\lambda_1=1.0$ for rectum, $\lambda_2=0.6$ for bladder, and $\lambda_3=0.6$ for body. Otherwise, the same parameters as in the liver case were used. Among sets of gantry and couch angles, 
$(0,0)$, $(28,0)$, $(60,0)$, $(92,0)$, $(128,0)$, $(154,0)$, $(186,0)$, 
$(212,0)$, $(246,0)$, $(288,0)$, $(324,0)$, $(358,0)$, after the computation six sets $(60,0)$, $(92,0)$, $(128,0)$, $(186,0)$, $(246,0)$, $(288,0)$ were selected.

\section{Discussion}
\label{discussion}

In the proposed algorithm, quantum annealing is not used to evaluate a set of beam angles but only to propose candidates. Each candidate is evaluated exactly by solving (\ref{LP}), and the surrogate model is used only to rank the sets of angles that have not been evaluated. This separation of roles is the reason why Theorem \ref{thm1} holds independently of the accuracy of the surrogate model and of the quality of the samples obtained by quantum annealing. A poor surrogate model or noisy samples from the annealer may increase the number of iterations, but they cannot lead the algorithm to a wrong answer. In this sense, the proposed scheme differs from \cite{Shinde-etal26}, in which a QUBO subproblem appears in an alternating minimization for a mixed integer program and no guarantee of global optimality is available.

The theorem is a worst-case statement. If $n_p$ and $n_{\rm max}$ are as large as $|Q_{\bar{L}}|-n_q$, the number of linear programs to be solved can be as large as that of exhaustive search. The practical value of the algorithm lies in the order of evaluation. Since the candidates are generated by minimizing the surrogate model, sets of angles with small values of $f_*$ are expected to be evaluated in early iterations. The choice of $n_p$ controls the trade-off between the computation time and the confidence in the optimality of the obtained set of angles. Since $|Q_{\bar{L}}|$ grows exponentially with $L$, an exhaustive evaluation is not feasible for clinically relevant numbers of candidate angles.

The quadratic surrogate model in Step 1 represents the effect of each angle and the pairwise interaction between two angles. Using the surrogate model only the ranking of the candidates matters for the algorithm. The number of coefficients, $1+L(L+1)/2$, grows quadratically with $L$, and the regularization parameter $\alpha$ becomes important when the number $n_t$ of evaluated sets is smaller than the number of coefficients. Factorization machines, which represent the quadratic coefficients by low-rank factors, reduce the number of parameters and have been successfully combined with Ising machines \citep{Kitai-etal20,Tamura-etal26}. The treatment of infeasible sets through $f_{\rm max}$ also affects the surrogate model. A large $f_{\rm max}$ may distort the fit for feasible sets, which is the reason why $f_{\rm max}$ is updated in Step 1.

The condition $\sum_lq_l=\bar{L}$ is imposed by the penalty term in (\ref{hami}). Samples that violate the condition are discarded, and a large penalty parameter $\gamma$ compresses the energy differences between the feasible states relative to the precision of the hardware.

Finally, the fluence map optimization in this paper minimizes the weighted mean doses to the OARs under a minimum dose constraint for the PTV. Clinically relevant criteria such as dose-volume constraints, maximum dose constraints, and homogeneity of the PTV dose were not included, and the deliverability of the fluence maps by multileaf collimators was not considered. Dose-volume criteria make the fluence map optimization nonconvex \citep{Wu-Mohan02}, and then $f_*(q)$ computed by a local method may not be the global minimum for a given $q$. The convergence result remains valid as long as $f_*(q)$ is a well-defined value that can be computed for each $q$, but its interpretation changes accordingly.
% The collision of the gantry with the couch or the patient for noncoplanar beams was also not considered and should be taken into account when the set of candidate angles is chosen.

\section{Conclusion}
\label{concl}

We introduced quantum annealing for the optimization problem of choosing beam angles. We tested our algorithm on the D-Wave annealer and showed its effectiveness. Moreover we gave a proof for the convergence of the proposed iterative scheme. Our approach works if $f_*(q)$ is defined in some way and it can be computed; the use of the linear programming is not necessary.

The use of QUBO in this paper is similar to \cite{Kitai-etal20} in the sense that the function to be minimized is approximated by a surrogate model which is given by a spin Hamiltonian. See recent review \citep{Tamura-etal26} for black-box optimization using factorization and Ising machines. The proposed algorithm in this paper may be improved with factorization.

The proposed algorithm can be applied to proton therapy, in which BAO is also used \citep{Shen-etal23}.

%
% Each of the commands below will create an unnumbered section with the appropriate heading.
% Remove any sections that are not relevant for your article.
% All sections except suppdata will be removed if the [anonymous] option is used.
% See iopjournal-guidelines.pdf for more information.
%

\ack{We would like to thank D-Wave Systems, Inc.~and Fixstars Corporation for providing access to their hardware and for computational assistance.}

%\funding{Sample text inserted for demonstration.}
% This section is a list of funder names and grant numbers

%\roles{Sample text inserted for demonstration.}
% List author names and the contributions made to the article, using terms from the NISO Contributor Roles Taxonomy (CRediT) https://credit.niso.org

\data{The data that support the findings of this study are available upon reasonable request from the authors.}
% For more information on IOP Publishing's research data policy see: https://publishingsupport.iopscience.iop.org/questions/research-data/

%\suppdata{Sample text inserted for demonstration.}

\section*{Ethical statement}

This study used only the publicly available, de-identified CORT dataset (Craft D, Bangert M, Long T, Papp D and Unkelbach J 2014 Supporting material for: ``Shared data for IMRT optimization research: the CORT dataset'', obtained from the GigaScience Database (GigaDB, https://doi.org/10.5524/100110) and released under a CC0 waiver. No new data were collected from human participants, and the dataset contains no information that could identify individual patients.

%\appendix

\section*{Appendix A. Quantum annealing}
\label{QA}

\subsection*{A.1 Schr\"{o}dinger equation}

The outline of QA is as follows \citep{Kadowaki-Nishimori98,Tanaka22}.

Ising spins $\sigma_i\in\{-1,1\}$ are introduced as
\be
\sigma_i=2q_i-1,\quad i=1,\dots,L.
\ee
The Hamiltonian (\ref{hami}) can be rewritten as
\ba
\mathcal{H}
&=
\frac{1}{4}\sum_{i=1}^{L-1}\sum_{j=i+1}^LJ_{ij}
+\frac{1}{2}\sum_{i=1}^Lh_i
+\frac{1}{4}\sum_{i=1}^{L-1}\sum_{j=i+1}^LJ_{ij}\sigma_i\sigma_j
\\
&+
\frac{1}{4}\sum_{i=1}^{L-1}\left(\sum_{j=i+1}^LJ_{ij}\right)\sigma_i
+\frac{1}{4}\sum_{i=2}^L\left(\sum_{j=1}^{i-1}J_{ji}\right)\sigma_i
+\frac{1}{2}\sum_{i=1}^Lh_i\sigma_i.
\ea
We will replace $\sigma_i$ in $\mathcal{H}$ with the Pauli matrix $\hat{\sigma}_i^z$ in the $z$ direction, whose eigenvalues are $\pm1$. We have
\be
\hat{\sigma}_i^z=\begin{pmatrix}1&0\\0&-1\end{pmatrix}.
\ee
Let us introduce
\be
\ket{\uparrow}=\begin{pmatrix}1\\0\end{pmatrix},\quad
\ket{\downarrow}=\begin{pmatrix}0\\1\end{pmatrix}.
\ee
We have
\be
\hat{\sigma}_i^z\ket{\uparrow}=\ket{\uparrow},\quad
\hat{\sigma}_i^z\ket{\downarrow}=-\ket{\downarrow}.
\ee
By redefining $J_{ij},h_i$, we give the quantum Hamiltonian $\hat{\mathcal{H}}$ that corresponds to (\ref{hami}) as
\be
\hat{\mathcal{H}}
=\sum_{i=1}^{L-1}\sum_{j=i+1}^LJ_{ij}\hat{\sigma}_i^z\hat{\sigma}_j^z
+\sum_{i=1}^Lh_i\hat{\sigma}_i^z.
\ee
By adding a time-dependent transverse magnetic field, we write the total Hamiltonian $\hat{\mathcal{H}}_{\rm tot}$ as
\be
\hat{\mathcal{H}}_{\rm tot}(t)
=A(t)\hat{\mathcal{H}}-B(t)\sum_{i=1}^L\hat{\sigma}_i^x,
\ee
where $A(0)=0$, $B(\tau)=0$ ($\tau$ is the annealing time). As $t$ moves from $0$ to $\tau$, $A(t)$ increases and $B(t)$ decreases. Here, the Pauli matrix in the $x$ direction is given by
\be
\hat{\sigma}_i^x=\begin{pmatrix}0&1\\1&0\end{pmatrix}.
\ee
We note that $\hat{\sigma}^x$ flips a spin:
\be
\hat{\sigma}^x\ket{\uparrow}=\ket{\downarrow},\quad
\hat{\sigma}^x\ket{\downarrow}=\ket{\uparrow}.
\ee
We decrease the transverse field $B$ to $0$ as $t$ changes from $t=0$ to $t=\tau$. The Hamiltonian $\hat{\mathcal{H}}_{\rm tot}(t)$ evolves according to the Schr\"{o}dinger equation:
\be
i\hbar\frac{\partial}{\partial t}\ket{\psi(t)}=
\hat{\mathcal{H}}_{\rm tot}(t)\ket{\psi(t)},
\ee
where $\hbar$ is the reduced Planck constant. The initial state is the superposition:
\be
\ket{\psi(0)}=\left(\frac{\ket{\uparrow}+\ket{\downarrow}}{\sqrt{2}}\right)^{\otimes L}
=\frac{\ket{\uparrow}+\ket{\downarrow}}{\sqrt{2}}\otimes\cdots\otimes
\frac{\ket{\uparrow}+\ket{\downarrow}}{\sqrt{2}}.
\ee
Note that $\ket{\psi(0)}$ is an eigenstate of $-\sum_{i=1}^L\hat{\sigma}_i^x$. If $B(t)$ goes to $0$ sufficiently slowly, $\ket{\psi(\tau)}$ becomes the ground state of $\hat{\mathcal{H}}$. In this way, the ground state is obtained with quantum annealing.

\subsection*{A.2 One-spin quantum annealing}

Let us consider
\be
\hat{\mathcal{H}}_{\rm tot}(t)=-hA(t)\hat{\sigma}^z-B(t)\hat{\sigma}^x,
\quad 0<t<\tau,
\ee
where $h>0$ is a constant and for example,
\be
A(t)=\frac{t}{\tau},\quad B(t)=\left(1-\frac{t}{\tau}\right).
\ee

We define
\be
\ket{\rightarrow}=\frac{\ket{\uparrow}+\ket{\downarrow}}{\sqrt{2}},\quad
\ket{\leftarrow}=\frac{\ket{\uparrow}-\ket{\downarrow}}{\sqrt{2}}.
\ee
We note that the eigenvalues and eigenvectors of $-h\hat{\sigma}^z$ are
\be
\left(-h,\;\ket{\uparrow}\right),\quad\left(h,\;\ket{\downarrow}\right),
\ee
and the eigenvalues and eigenvectors of $-\hat{\sigma}^x$ are
\be
\left(-1,\;\ket{\rightarrow}\right),\quad\left(1,\;\ket{\leftarrow}\right).
\ee

\begin{figure}[ht]
\centering
\includegraphics[width=0.4\textwidth]{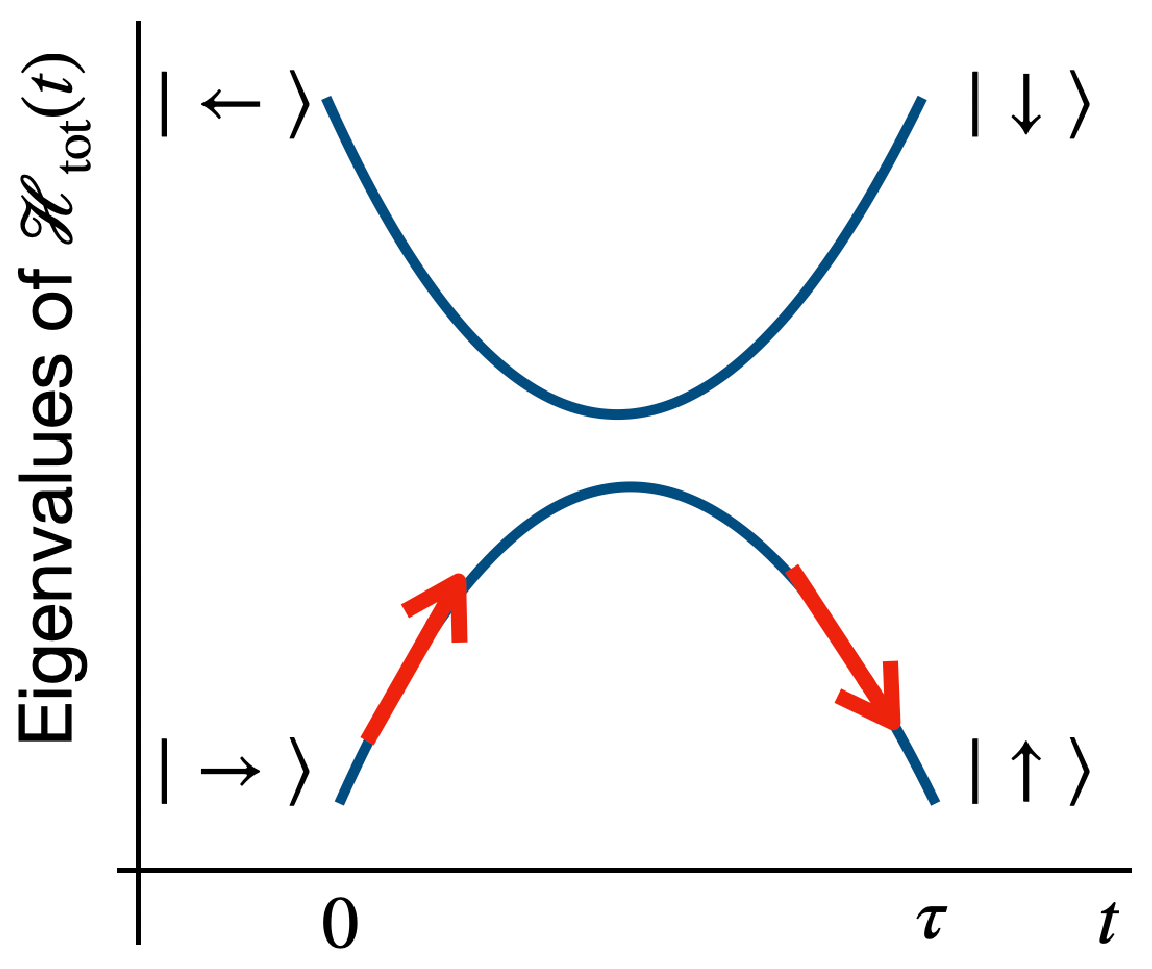}
\caption{
One-spin quantum annealing.
}
\label{fig:qa}
\end{figure}

As shown in Fig.~\ref{fig:qa}, the ground state changes from $\ket{\rightarrow}$ to $\ket{\uparrow}$ during the annealing process.

\end{document}